\documentclass[sigconf,balance=false,nonacm]{acmart}
\usepackage{tikz}
\definecolor{deepblue}{HTML}{254A78}
\definecolor{pine}{HTML}{00695F}
\definecolor{rust}{HTML}{A34913}
\begin{document}
\title[Hybrid Retrieval under Conformal Filtering]{An Empirical Study of Hybrid Retrieval Gains under Conformal Filtering}
\author{Muhammad Aimal Rehman}
\email{mrehman3@gsu.edu}
\affiliation{\institution{Georgia State University}\city{Atlanta}\state{Georgia}\country{USA}}
\author{Chi-Kuang Yeh}
\email{cyeh@gsu.edu}
\affiliation{\institution{Georgia State University}\city{Atlanta}\state{Georgia}\country{USA}}
\renewcommand{\shortauthors}{Rehman and Yeh}

\begin{abstract}
Hybrid retrieval can elicit more answers from a language model than dense retrieval alone. How many of those gains reach users when a conformal filter can withhold an answer? We study this question in retrieval-augmented generation by separating initial abstentions from answers suppressed after generation. Across question answering benchmarks, hybrid retrieval generally retains an advantage in answer rate over dense retrieval, although the gap narrows at the strictest factuality target. On NewsQA, the filter removes enough hybrid answers to reverse the ranking at the greater retrieval depth. This reversal is sensitive to the calibration split. An exploratory replication with Claude preserves the aggregate advantage but does not reproduce the reversal. BM25 remains competitive with both approaches. Tracking answers through generation and filtering reveals where a retrieval advantage diminishes, disappears or changes direction.
\end{abstract}

\maketitle

\section{Introduction}

On a test set of 300 NewsQA questions, replacing dense retrieval with hybrid retrieval elicited 36 more answers from GPT-6 Luna. Yet users of the filtered system would have received 13 fewer answers. The filter withheld 49 more answers from the hybrid system than from the dense system. Evaluating these retrievers immediately after generation would therefore have favored the system that ultimately answered fewer questions.

Retrieval-augmented generation (RAG) provides language models with external evidence to support their responses~\cite{lewis}. Hybrid retrieval combines lexical and semantic matching to exploit their complementary strengths. However, improvements in retrieval do not necessarily translate into greater answer availability when generated responses are subject to factuality control. A generator may abstain when the retrieved evidence is insufficient, while a subsequent conformal filter may withhold an answer whose score fails to exceed a calibrated threshold~\cite{mohri,feng}.

Previous studies have examined conformal factuality control in multi-hop and agentic RAG, demonstrating the importance of considering factual support alongside answer availability~\cite{multi,agent}. An outstanding question is whether the relative advantages of different retrieval strategies persist once their generated answers undergo conformal filtering. In particular, an initial advantage from combining lexical and dense retrieval may diminish or even reverse when the resulting systems are calibrated to the same factuality target.

We investigate this question by comparing BM25, dense retrieval and reciprocal rank fusion on SQuAD, NewsQA and HotpotQA. We distinguish initial generator abstentions from subsequent filtering decisions and examine how retrieval gains vary with retrieval depth, factuality target and calibration split. An exploratory comparison with a second generator further examines whether the observed patterns persist across model families.

\section{Related Work}

\paragraph{Retrieval and answer selection.}
Reciprocal rank fusion (RRF) combines ranked lists without requiring retrieval scores to share a common scale~\cite{rrf}. The effectiveness of hybrid retrieval depends on the choice of fusion function and its parameterization~\cite{bruch}, while BM25 remains competitive across heterogeneous collections~\cite{beir}. These observations motivate comparisons with both constituent retrievers. In RAG, the sufficiency of retrieved evidence and a generator's ability to use that evidence are distinct considerations~\cite{joren}. Prompting can also influence generator refusals~\cite{live}, affecting the relationship between answer availability and accuracy in selective question answering~\cite{kamath}. We distinguish these initial refusals from subsequent filtering decisions. Unlike studies that vary document count at a fixed context length~\cite{levy}, our depth comparison appends lower-ranked passages to the existing context.

\begingroup
\emergencystretch=3em
\paragraph{Conformal methods for RAG}
Conformal prediction has been applied to several stages of RAG. TRAQ constructs prediction sets for question answering~\cite{traq}, while C-RAG provides bounds on generation risks~\cite{crag}. Other approaches calibrate the selection of retrieved passages or evidence snippets~\cite{geissler,trec}. Mohri and Hashimoto~\cite{mohri} introduced post-generation claim filtering for factuality control. Feng et al.~\cite{feng} subsequently incorporated retrieved evidence into claim scoring. Recent work has also examined the loss of information associated with increasingly stringent factuality requirements~\cite{chen}.

\paragraph{Conformal filtering across retrieval strategies}
Prior work on multi-hop RAG~\cite{multi} examined the applicability of claim-level conformal filtering when answering questions requires evidence gathered across multiple retrieval steps. Subsequent work on agentic RAG~\cite{agent} investigated factuality control under adaptive retrieval, where a language model determines whether to issue additional queries or terminate retrieval. Both studies examined the relationship between factual support, claim retention and abstention within their respective retrieval settings.

The present study examines a complementary question concerning the relative performance of retrieval strategies under conformal filtering. We adapt the scoring rule of Feng et al.~\cite{feng} to individual answer phrases and compare lexical, dense and hybrid retrieval under separately calibrated thresholds. By separating initial answer availability from subsequent answer removal, we quantify how much of a retrieval advantage survives filtering and identify conditions under which the ordering of retrievers changes.
\endgroup

\section{Study Design}

\subsection{Questions and retrieval}

We sample 500 development questions each from SQuAD v1.1~\cite{squad} and the MRQA~\cite{mrqa} versions of NewsQA~\cite{news} and HotpotQA~\cite{hot}. We select at most one question per eligible context record and exclude questions on a prior pilot exclusion list. Each benchmark contributes 200 calibration and 300 test questions. The two sets have disjoint article titles for SQuAD and disjoint context record identifiers for NewsQA and HotpotQA.

We pool the development contexts within each benchmark, separating HotpotQA paragraphs before chunking. We use the FLAN-T5-small tokenizer to form 128-token passages with 20 tokens of overlap. Deduplication after decoding leaves 4,073 SQuAD, 4,436 NewsQA and 15,432 HotpotQA passages. Each query searches its entire collection, which includes the source context without identifying it to the retriever.

BM25Okapi~\cite{bm} uses lowercased word tokens. Dense retrieval ranks passages by cosine similarity to the question using the quantized ONNX version of \texttt{all-MiniLM-L6-v2}~\cite{sbert}\footnote{\url{https://huggingface.co/sentence-transformers/all-MiniLM-L6-v2}}. We truncate at 256 wordpieces, average non-padding token vectors and normalize to unit length. Hybrid retrieval fuses the top 20 results from each list. A passage earns $1/(60+r)$ for each list in which it appears at one-based rank $r$. We sum these contributions and break ties by ascending corpus index. No learned reranker is used. Each generator sees the first $k\in\{3,5\}$ passages in rank order. The five-passage condition appends two passages without changing the first three.

\subsection{Generation and support judgments}

GPT-6 Luna is the primary generator. In a subsequent exploratory experiment we use Claude Haiku 5.5 with the same questions, ordered passages, instructions and answer schema. We ask for the shortest exact phrase supported by the passages and require \texttt{UNKNOWN} when evidence is insufficient. We count this response as an initial abstention. Within each generator, identical requests share a response. The 9,000 combinations of question, retriever and depth yield 8,742 distinct generation requests per model.

For each nonempty answer, GPT-5.4 mini (2026-03-17 snapshot) receives the question, ranked passages, answer and reference aliases. The judge must find that the answer fully addresses the question, agrees in meaning with a reference and follows from the passages individually or jointly. It sees no retriever name, scores, split or threshold. We use structured outputs, set OpenAI reasoning effort to \texttt{none} and disable Claude thinking with low effort. The primary run required 6,103 distinct judgments. We reused 3,414 judgments for Claude where the complete judge request matched exactly.

\subsection{Conformal answer selection}

For a question $q$, a nonempty answer $y$ and retrieved passages $P_k$, let $c$ denote cosine similarity between normalized MiniLM embeddings. Following Feng et al.~\cite{feng}, we score the whole phrase by
\begin{equation}
s(q,y,P_k)=\max\left\{0,\max_{p\in P_k} c(q,p)c(y,p)\right\}.
\label{eq:score}
\end{equation}
For fixed $q$ and $y$, adding passages cannot lower this maximum. It can nevertheless change the generated phrase and the threshold it must clear.

We calibrate separately for each dataset, generator, retriever and depth. For calibration question $i$, set $Z_i=s_i$ if the generator supplies an answer that the judge rejects. Set $Z_i=-1$ for a supported answer or an initial abstention. For target $t$ and $n=200$, let $\tau_t$ be the $\lceil(n+1)t\rceil$-th smallest calibration value, or $+\infty$ if the rank exceeds $n$. We release a nonempty answer only when $s>\tau_t$, withholding ties.

Under exchangeability of calibration and future $Z$ values, the split-conformal rank argument~\cite{cp} gives
\[
\Pr(Z_{\mathrm{new}}>\tau_t)\leq 1-t.
\]
The event on the left is an answer that passes the filter but fails the support check. The probability averages over all questions, even those on which the system abstains. The bound therefore says nothing directly about the fraction of \emph{returned} answers that the judge accepts.

At our primary target of 90\%, the threshold is the 181st order statistic. If at most 19 calibration answers are unsupported, at least 181 values equal $-1$ and every nonempty answer passes. At 95\%, the corresponding limit falls to nine. A small change in the number of calibration errors can thus determine whether the filter intervenes at all.

\subsection{Outcomes and comparisons}

Of $N$ test questions, let $R$ receive an answer, $U$ receive an answer judged unsupported and $E$ receive an exact reference match. We report marginal factuality $F=1-U/N$, exact match among returned answers $\mathrm{EM}=E/R$ and answer rate $A=R/N$. For EM we lowercase, remove ASCII punctuation and English articles, and normalize whitespace. A match requires a nonempty normalized string. EM is undefined if $R=0$. We compute metrics within each dataset and average the three datasets equally.

Let $G_j$ count answers initially generated with retriever $j$ and $L_j$ count those withheld by filtering. For hybrid ($H$) and dense ($D$) retrieval on the same questions,
\begin{equation}
R_H-R_D=(G_H-G_D)-(L_H-L_D).
\label{eq:gap}
\end{equation}
The first difference measures the initial lead. The second measures how much more often the filter intervenes for hybrid retrieval. These are net counts. The systems may answer different questions even when the counts agree.

We evaluate targets of 80\%, 85\%, 90\% and 95\% on the original split using cached answers. For GPT-6 Luna alone, we also examine 50 alternative partitions per dataset. For each integer from 0 to 49, we seed Python's \texttt{random.Random} with the dataset code (D01, D02 or D03 in benchmark order) concatenated with the integer's decimal representation. We shuffle source groups from their original order and use subset-sum search to take the first feasible 200-question calibration set. The other 300 questions form the test set. These overlapping partitions measure sensitivity to assignment, not variation across independent samples.

\section{Results}
\begin{table}[t]
\caption{Macro averages (\%) on the original split. F is marginal factuality, EM is exact match among returned answers and A is answer rate. The filter targets 90\%.}
\label{tab:main}
\centering
\begin{tabular*}{\columnwidth}{@{\extracolsep{\fill}}clrrrrrr@{}}
\toprule
& &\multicolumn{3}{c}{Before filtering}&\multicolumn{3}{c}{After filtering}\\
\cmidrule(lr){3-5}\cmidrule(l){6-8}
$k$ & Retriever & F & EM & A & F & EM & A \\
\midrule\multicolumn{8}{@{}l}{\textit{GPT-6 Luna}}\\
3 & BM25 & 91.44 & 58.90 & 72.44 & 93.44 & 58.63 & 64.89\\
 & Dense & 90.89 & 55.58 & 59.67 & 93.00 & 54.01 & 52.11\\
 & Hybrid & 91.44 & 58.96 & 71.11 & 93.78 & 56.07 & 60.44\\
5 & BM25 & 91.44 & 58.04 & 75.22 & 93.56 & 56.56 & 67.00\\
 & Dense & 90.67 & 55.02 & 65.11 & 92.89 & 53.97 & 57.22\\
 & Hybrid & 91.67 & 57.54 & 75.89 & 94.67 & 54.58 & 62.56\\
\midrule\multicolumn{8}{@{}l}{\textit{Claude Haiku 5.5}}\\
3 & BM25 & 92.00 & 62.20 & 71.78 & 94.67 & 62.22 & 60.56\\
 & Dense & 91.56 & 59.34 & 58.33 & 94.56 & 57.67 & 49.67\\
 & Hybrid & 93.11 & 62.92 & 69.11 & 95.00 & 62.40 & 60.44\\
5 & BM25 & 91.22 & 62.90 & 75.22 & 93.44 & 62.56 & 65.44\\
 & Dense & 91.44 & 61.46 & 62.44 & 94.78 & 60.38 & 52.11\\
 & Hybrid & 91.11 & 62.31 & 76.33 & 94.33 & 61.69 & 64.00\\
\bottomrule
\end{tabular*}
\end{table}
\subsection{How much of the initial lead survives?}

At the 90\% target, hybrid retrieval with GPT-6 Luna initially answered 11.44 percentage points (pp) more questions than dense retrieval at $k=3$. After filtering, the gap was 8.33~pp. At $k=5$ the gap fell from 10.78 to 5.33~pp (Table~\ref{tab:main}). Hybrid retained an advantage in answer rate and conditional EM at both depths. BM25, however, returned more answers than either alternative and achieved the highest conditional EM after filtering.

Filtering increased hybrid marginal factuality by 2.33 and 3.00~pp at three and five passages, respectively. Conditional EM fell by 2.89 and 2.96~pp. The filter can reduce the number of unsupported returns while also removing many exact matches. A gain in marginal factuality alone therefore provides little guidance about the quality of the answers that remain.

\begin{table}[t]
\caption{Answers generated $\to$ answers returned at the 90\% target, out of 300 questions per row and retriever. A single count means the filter removed no answers.}
\label{tab:counts}
\centering
\begin{tabular*}{\columnwidth}{@{\extracolsep{\fill}}lcrrr@{}}
\toprule
Dataset & $k$ & BM25 & Dense & Hybrid \\
\midrule\multicolumn{5}{@{}l}{\textit{GPT-6 Luna}}\\
SQuAD & 3 & 254 & 228 & 257\\
 & 5 & 262 & 237 & 269\\
NewsQA & 3 & $ 217\to 149$ & $ 165\to 97$ & $ 209\to 113$\\
 & 5 & $ 217\to 143$ & $ 186\to 115$ & $ 222\to 102$\\
HotpotQA & 3 & 181 & 144 & 174\\
 & 5 & 198 & 163 & 192\\
\midrule\multicolumn{5}{@{}l}{\textit{Claude Haiku 5.5}}\\
SQuAD & 3 & 246 & 225 & 250\\
 & 5 & 256 & 229 & 259\\
NewsQA & 3 & $ 215\to 125$ & $ 159\to 81$ & $ 199\to 121$\\
 & 5 & $ 216\to 135$ & $ 180\to 87$ & $ 227\to 117$\\
HotpotQA & 3 & $ 185\to 174$ & 141 & 173\\
 & 5 & $ 205\to 198$ & 153 & $ 201\to 200$\\
\bottomrule
\end{tabular*}
\end{table}
\subsection{Where the ranking changes}

For GPT-6 Luna, all removals at 90\% occurred on NewsQA (Table~\ref{tab:counts}). At three passages, hybrid generated 44 more answers than dense retrieval but lost 28 more to the filter, leaving a lead of 16. At five passages, hybrid generated 222 answers and dense retrieval generated 186. The filter removed 120 hybrid answers and 71 dense answers. By Eq.~\eqref{eq:gap}, the initial lead of 36 became a deficit of 13.

The extra passages also changed the comparison within hybrid retrieval. Moving from three to five passages on NewsQA yielded 13 additional initial answers but 11 fewer final answers. Across the other two collections the same increase in depth yielded 30 more final answers. Averaging across collections conceals the direction of the change on NewsQA.

\subsection{An exploratory replication with Claude}

Claude retained a hybrid advantage over dense retrieval in answer rate on each of the three datasets at both depths at 90\%. The mean gap was 10.78~pp at three passages and 11.89~pp at five. At three passages the initial lead of 97 answers across the three test sets survived intact. At five passages the lead fell from 125 answers to 107. Conditional EM favored hybrid by 4.73 and 1.31~pp. Marginal factuality favored hybrid by 0.44~pp at three passages and dense retrieval by 0.44~pp at five. BM25 again returned the most answers on average, although its lead over hybrid at three passages amounted to just one answer across 900 questions.

On NewsQA at five passages, Claude generated 47 more answers with hybrid than with dense retrieval. The filter removed 110 hybrid answers and 93 dense answers, leaving hybrid ahead by 30. Thus, the reversal with GPT-6 Luna did not recur with Claude. On HotpotQA, the filter withheld just one hybrid answer at five passages with Claude. That answer was an exact match. All of Claude's gains in hybrid marginal factuality at the primary target came from NewsQA.

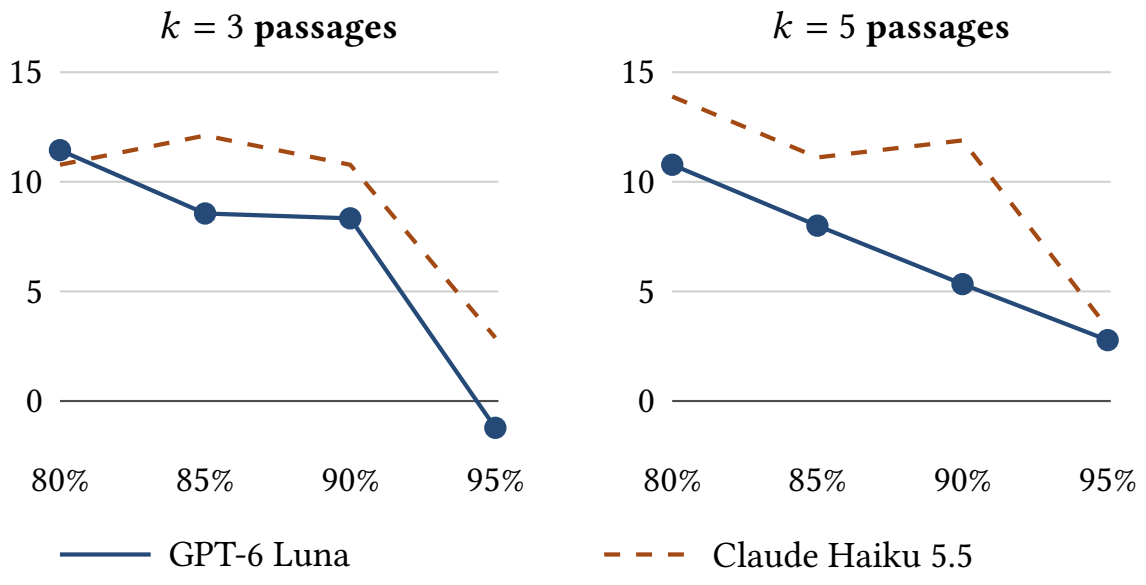
\begin{figure}[t]
\centering
\begin{tikzpicture}[font=\footnotesize,x=1cm,y=0.145cm]
\foreach \offset/\depth in {0/3,4.05/5}{
\begin{scope}[shift={(\offset,0)}]
\node at (1.45,17) {\textbf{$k=\depth$ passages}};
\foreach \v in {0,5,10,15}{
\draw[black!18] (0,\v)--(2.9,\v);
\node[left] at (0,\v) {\v};}
\draw[black!70] (0,0)--(2.9,0);
\foreach \i/\t in {0/80,1/85,2/90,3/95}
\node at ({\i*.96},-3.6) {\t\%};
\end{scope}}
\draw[thick,deepblue] plot[mark=*,mark size=1.7pt] coordinates {(0.00,11.44444) (0.96,8.55556) (1.92,8.33333) (2.88,-1.22222)};
\draw[thick,deepblue] plot[mark=*,mark size=1.7pt] coordinates {(4.05,10.77778) (5.01,8.00000) (5.97,5.33333) (6.93,2.77778)};
\draw[thick,rust,dashed] plot[mark=square*,mark size=1.7pt] coordinates {(0.00,10.77778) (0.96,12.11111) (1.92,10.77778) (2.88,2.88889)};
\draw[thick,rust,dashed] plot[mark=square*,mark size=1.7pt] coordinates {(4.05,13.88889) (5.01,11.11111) (5.97,11.88889) (6.93,3.33333)};
\draw[deepblue,thick] (0,-7)--(.6,-7) node[right,black]{GPT-6 Luna};
\draw[rust,thick,dashed] (3.6,-7)--(4.2,-7) node[right,black]{Claude Haiku 5.5};
\end{tikzpicture}
\caption{Filtered answer rate for hybrid minus dense retrieval in percentage points across factuality targets. Each point averages the three datasets on the original split.}
\Description{Both generators favor hybrid retrieval at both depths through the 90 percent target. At 95 percent the gap narrows and becomes negative for GPT-6 Luna at three passages.}
\label{fig:gap}
\end{figure}
\subsection{Sensitivity to target and partition}

Hybrid returned more answers than dense retrieval in 15 of the 16 comparisons formed by crossing generator, depth and target (Figure~\ref{fig:gap}). The exception was GPT-6 Luna at three passages and 95\%, where dense retrieval led by 1.22~pp. At five passages with Claude, hybrid still led by 3.33~pp at 95\%, but its conditional EM was 2.91~pp lower. The answer rate advantage did not consistently extend to exact match.

\begin{table}[t]
\caption{Filtered hybrid minus each comparator for GPT-6 Luna at the 90\% target. Entries are mean differences in percentage points over 50 alternative partitions. Parentheses give the standard deviation of the answer rate difference.}
\label{tab:stability}
\centering
\begin{tabular*}{\columnwidth}{@{\extracolsep{\fill}}clrrr@{}}
\toprule
$k$ & Comparator & $\Delta$F & $\Delta$EM & $\Delta$A (SD)\\
\midrule
3 & Hybrid, raw & $+2.28$ & $-2.39$ & $-9.67$ (2.33)\\
  & Dense, filtered & $-0.08$ & $+1.70$ & $+8.79$ (2.31)\\
  & BM25, filtered & $-0.99$ & $-1.44$ & $-0.38$ (2.69)\\
\midrule
5 & Hybrid, raw & $+2.81$ & $-2.73$ & $-11.66$ (2.13)\\
  & Dense, filtered & $+0.60$ & $+1.56$ & $+6.67$ (2.13)\\
  & BM25, filtered & $+0.24$ & $-1.19$ & $-2.39$ (2.52)\\
\bottomrule
\end{tabular*}
\end{table}

At 90\%, the aggregate hybrid answer rate exceeded the dense answer rate in all 50 alternative GPT-6 Luna partitions at each depth (Table~\ref{tab:stability}). The mean gap was 8.79~pp (SD 2.31) at three passages and 6.67~pp (SD 2.13) at five. Hybrid led in conditional EM in 48 and 46 partitions, respectively. On NewsQA at five passages the mean answer rate gap was $+0.59$~pp, compared with $-4.33$~pp on the original split. Hybrid led in 28 of the 50 alternative partitions on this collection. The reversal on the original split is consequently weak evidence for preferring dense retrieval on NewsQA in general.

\section{Implications and Limitations}

Distinguishing initial abstentions from filtered answers is essential. On NewsQA at five passages, filtering reduced unsupported returns for GPT-6 Luna with hybrid retrieval from 54 to 27 but removed 120 answers, including 55 exact matches.

Our study uses collections containing source contexts, one encoder, one fusion rule and short answers. Retrieval depth varies with context length, and passage-level scoring may undervalue distributed evidence. The automated judge shares a provider with the primary generator, combines support with reference agreement and may introduce systematic errors. Group separation does not ensure exchangeability. Some examples were examined during development, and both the exploratory Claude comparison and repeated partitions reuse the original questions.

\section{Conclusion}

Hybrid retrieval retained an average answer rate advantage over dense retrieval at the primary target with both generators. BM25 returned the most answers at both depths. The NewsQA comparison shows why the initial lead alone can mislead. Whether the lead survives depends on how many additional answers the filter removes.
\\

\noindent\textbf{Code:}\\
\url{https://github.com/aimalrehman92/hybrid-conformal-rag}

\section*{Generative AI disclosure}
OpenAI ChatGPT and Codex assisted with study design, code, analysis, literature search, drafting and revision, including tables, the figure and references. GPT-6 Luna and Claude Haiku 5.5 generated answers. GPT-5.4 mini judged support.

\end{document}